# Accelerating night light from data centers reaches millions of residents

Zhengyi Cui,[1] Eleanor Xu,[2] Yang Liu,[3] Qian Xiao,[4] Hao Feng,[5] and Yun Hang[1, *]

[1] Department of Environmental and Occupational Health Sciences, School of Public Health, University of Texas Health Science Center at Houston, Houston, TX 77030, United States

[2] Clinical Psychology Program, Department of Psychology, University of Houston, Houston, TX 77204, United States

[3] Gangarosa Department of Environmental Health, Rollins School of Public Health, Emory University, Atlanta, GA 30322, United States

[4] Department of Epidemiology, School of Public Health, University of Texas Health Science Center at Houston, Houston, TX 77030, United States

[5] Department of Biostatistics and Data Science, School of Public Health, University of Texas Health Science Center at Houston, Houston, TX 77030, United States

[*]Corresponding Author. E-mail: yun.hang@uth.tmc.edu

## Abstract

Artificial intelligence has accelerated data center construction and strained power grids and planning systems. However, the light that data center campuses add near residences is little studied, although night light has been linked to shorter sleep and other health effects. We assembled 621 data center campuses worldwide with satellite night radiance for 2014–July 2026 and found that the radiance they added per year rose 2.6 times after ChatGPT’s release in November 2022. We estimated from 520 planned campuses that new campuses would appear 9.3 times as often by 2028 as in December 2022–July 2026. The campus light likely moved about 190,000 residents within 2 km from unlit to lit and raised the night radiance of about 4.3 million residents already lit by more than 5 $nW\ cm^{-2}\ sr^{-1}$. Most residents moved from unlit to lit lived in rural or peri-urban areas, and campuses with less lit land around them moved a larger percentage of nearby residents from unlit to lit. If campuses could be sited at least 2 km from populated land, the number of residents with such a rise would fall by a median of 86%. Night light may be considered alongside power supply when new campuses are planned.

## 1. Introduction

Data centers house the servers, storage systems and networking equipment behind digital services such as websites, cloud platforms and media streaming.[1,2] After a decade of limited growth from 2007, global data center electricity consumption rose by around 12% per year from 2017, more than four times the yearly growth of total electricity consumption, and reached about 415 terawatt-hours (TWh) in 2024.[1] More recently, the rated power of the computing equipment installed in data centers worldwide rose by 44% between 2023 and 2025, and the wave of project applications is stretching planning and regulatory systems.[3] Among countries, the United States accounted for nearly 45% of global data center electricity consumption in 2024 and mainly drove the acceleration that began in 2017.[1] More than 3,000 data centers have been mapped in the United States alone, and their annual electricity use held at about 60 TWh in 2014–2016 before nearly tripling to 176 TWh in 2023.[4] Lawrence Berkeley National Laboratory projected that US data centers would use 325–580 TWh in 2028, raising their percentage of national electricity consumption from 4.4% in 2023 to 6.7–12.0%.[4]

Growing demand for artificial intelligence (AI) services is giving rise to a new generation of data centers designed specifically for AI.[3] Since the public release of ChatGPT on 30 November 2022, chatbots built on large language models have passed into everyday use.[5,6] These models run on specialized chips housed, powered and cooled by data centers.[1] In 2025, electricity consumption grew by 50% worldwide at AI-focused data centers filled with servers carrying AI chips.[3] The International Energy Agency projected that this consumption would more than triple to around 465 TWh by 2030, while consumption at all data centers worldwide would roughly double from 485 TWh in 2025 to around 945 TWh.[1,3] This growth already shows on individual grids. For example, data centers in the US state of Texas made up about three quarters of the large loads queuing for connection to the state grid, and this queue grew from 63 gigawatts (GW) in December 2024 to over 230 GW in January 2026, almost three times the state’s record peak demand.[3]

A data center campus adds large industrial buildings to its land, together with rows of backup generators, industrial cooling equipment and electrical substations.[2] Running these facilities consumes water and electricity while producing noise and air pollution, raising concerns in nearby communities.[7] Studies of the local effects of data center campuses have found downwind air on average 0.7–0.9 °C warmer than upwind in the Phoenix area of Arizona, and noise of an estimated 40–59 decibels that prompted complaints in Virginia.[2,8] Data center campuses are also increasingly built near residences, and in Virginia 29% of operating data center properties lie within 200 feet (about 61 m) of residentially zoned land.[2] The floodlights and other bright security lighting at these data center campuses therefore add to the outdoor light at night around nearby residences and may affect residents’ health.[2,9–14] However, night light from data center campuses has received little research attention.

Artificial light at night has been linked to adverse effects on human health.[15,16] Studies of outdoor light at night at residences associated brighter nights with shorter sleep, mood and anxiety disorders, diabetes, depressive symptoms and breast cancer.[9–14] Among 13,474 Chinese adults aged 65 and over, the odds ratio for sleep of 6 h or less was 1.25 (95% confidence interval [CI] 1.10–1.42) in the brightest radiance quartile compared with the darkest.[9] Other studies found that the brightest exposure group had 1.29 times the odds of depressive symptoms among Korean adults, 1.28 times the diabetes prevalence among Chinese adults and 1.11 times the breast cancer risk across 17 studies.[11,12,16] These associations followed a dose-response relationship, with diabetes prevalence 7% higher per quintile of exposure and breast cancer risk rising with exposure before flattening.[11,16] Added night light may therefore matter more at dark residences than at already bright ones.

Earlier studies read satellite night radiance at residences to relate outdoor light at night to sleep and disease and to trace the light that an energy build-out added in the rural United States.[9–14,17] Recent inventories have also located large data centers from satellite imagery, permits and public documents, and image features such as night light can be used to locate data centers.[18,19] Building on these efforts, we measured the night light that data center campuses added around nearby residences worldwide. We assembled 621 large, standalone data center campuses worldwide from OpenStreetMap, the Epoch AI register, operator site lists and satellite imagery and joined them to monthly Visible Infrared Imaging Radiometer Suite (VIIRS) night radiance and WorldPop population around each campus.[18,20–30] We compared the light added before and after the release of ChatGPT, estimated the light that planned campuses would add and counted the nearby residents whose night radiance rose. We then described the areas in which these residents lived and showed how many of them would no longer have such a rise if campuses were sited farther from populated land.

## 2. Results and Discussion

### 2.1. Campus Night Light Timing and Brightness

Of the 621 operating campuses worldwide, 606 (97.6%) had a mean night radiance of at least 5 nW $cm^{-2}$ $sr^{-1}$ within their boundaries in the AI build-out period (December 2022–July 2026; Figure 1). We used this radiance as the lit level to separate lit from unlit land and counted these campuses as lit (Section 4.4). The median lit campus reached more than seven times the lit level (36.0 nW $cm^{-2}$ $sr^{-1}$), while towns of a few hundred residents in the western United States usually just exceed this lit level.[31] The lit campuses were spread across 41 countries but concentrated in a few of them. The United States and China together held almost two thirds of the lit campuses (275 and 105), and the eleven countries with at least 10 lit campuses held more than four fifths (Table S1). These two countries also accounted for nearly 45% and around 25% of global data center electricity consumption in 2024, and their percentages of the lit campuses were roughly similar (45.4% and 17.3%).[1]

The light added by data center campuses accelerated through the AI build-out. We compared the night radiance at the lit campuses in the baseline (2014–2015), in the pre-build-out year (the 12 months before the release of ChatGPT in November 2022) and in the AI build-out period (Section 4.4). The mean yearly addition of night radiance at the lit campuses was 165% higher after the pre-build-out year than before it (95% CI 118–221%). The yearly addition rose from 168 nW $cm^{-2}$ $sr^{-1}$ in 2016 to 1,475 in the pre-build-out year and 3,161 in the 12 months to July 2026 (Figure 2). The yearly addition grew by 240 nW $cm^{-2}$ $sr^{-1}$ each year from 2016 to July 2026 (95% CI 202–277; Section 4.4). The faster addition of night radiance in the AI build-out period coincided with the growth of AI-focused data centers.[3] The surroundings 5–10 km from the same campuses also brightened, but their brightening accelerated less than the brightening at the campuses. The yearly rise in night radiance of these surroundings was only 68% higher after the pre-build-out year than before it (compared with 165% at the campuses; difference 97 percentage points, 95% CI 41–153). Lit land brightened in most countries from 2012 to 2016, and part of the acceleration at the campuses may be due to this wider brightening.[31] However, most of this acceleration was likely due to the campuses themselves. The night radiance added at the lit campuses in the AI build-out period also differed by country. The United States supplied almost two thirds of the night radiance added worldwide in this period (Figure 3). The mean yearly addition was 26 times as high after the pre-build-out year as before it in Malaysia and 4.8 times as high in Mexico, and it turned negative in France (Figure 4).

Existing campuses continued to expand and supplied more of the added night radiance than new campuses. Campuses already operating before the AI build-out period supplied 64.3% of the night radiance added, and the 85 campuses with an onset in the same period (Section 4.4) supplied the other 35.7%. The yearly addition of the campuses already operating more than tripled from the pre-build-out year to the 12 months to July 2026 (961 to 3,025 nW $cm^{-2}$ $sr^{-1}$; Figure 2), and their addition per campus more than doubled (2.0 to 5.1 nW $cm^{-2}$ $sr^{-1}$). Although new campuses supplied the smaller percentage of the added night radiance, they lit up more brightly in the AI build-out period. Each new campus added 1.5 times as much radiance in its first year (11.5 compared with 7.9 nW $cm^{-2}$ $sr^{-1}$; 95% CI of the ratio 1.1–1.8). The new campuses were brighter but no larger than the earlier campuses (median area 40.9 ha compared with 45.9 ha). A new data center needs land, planning approval and a grid connection before it can operate, and new large loads wait in long connection queues.[1,3] An existing campus has already passed these steps, and the leading AI companies that each seek tens of gigawatts of new capacity may therefore add it faster at existing campuses than at new ones.[3]

Both the building of new data center campuses and the expansion of existing campuses would continue. The sources listed 520 further campuses under construction, planned or announced (Table S1). If they begin operating by December 2028 as planned, new campuses would appear 9.3 times as often as in the AI build-out period (about 215 per year compared with 23.2) and add radiance 8.5 times as fast. These 520 campuses would add 7,770–17,925 nW $cm^{-2}$ $sr^{-1}$ (25th–75th percentiles of the rise per campus). Without any expansion of existing campuses, they would raise the summed radiance of the currently operating campuses by about a third in the United States (36.3%) and by more than five times in India (523%). If the expansion of the currently operating campuses continues along the fitted trend, their summed radiance would rise by about 6,300 nW $cm^{-2}$ $sr^{-1}$ to about 34,900 in the 12 months to November 2028 (95% CI 33,900–35,800). By 2028, the night radiance added by the new campuses would exceed the night radiance added by this expansion.

## 2.2. Residents Reached by Campus Night Light

The light from the campuses raised the night radiance of residences that were already lit and moved residences that were still unlit above the lit level. Summed over the 606 lit campuses, 17,501,867 residents lived within 2 km of a campus (Section 4.5). Of these residents, 95.1% were already lit in the baseline and 4.9% were not (Table S2). The night radiance at the residences already lit rose by 3.8 nW $cm^{-2}$ $sr^{-1}$ on average and 39.5% of the residents had a rise of more than 5 nW $cm^{-2}$ $sr^{-1}$ (Figure 5). Of the residents already lit with a rise above 5 nW $cm^{-2}$ $sr^{-1}$, three quarters had a rise of 5–20 nW $cm^{-2}$ $sr^{-1}$. Four countries held 66.2% of the residents already lit with a rise above 5 nW $cm^{-2}$ $sr^{-1}$ (China 29.9%, the United States 13.0%, India 12.3% and Russia 11.0%). In contrast, the night radiance at the residences of the 861,810 residents still unlit in the baseline rose by 5.1 nW $cm^{-2}$ $sr^{-1}$ on average and moved above the lit level of 5 nW $cm^{-2}$ $sr^{-1}$ for 53.3% of them in the AI build-out period. Among the residents who moved from unlit to lit, about half had a rise of at most 5 nW $cm^{-2}$ $sr^{-1}$ (48.9%). Four countries held 84.3% of the residents who moved from unlit to lit (China 57.9%, Bangladesh 14.0%, the United States 6.9% and Indonesia 5.6%).

Whether a campus was built on dark or lit land was closely related to how many of its nearby residents moved from unlit to lit. Across the 603 lit campuses with residents, campuses with less lit land 5–10 km around them moved a larger percentage of their residents within 2 km from unlit to lit (Spearman −0.69, 95% CI −0.75 to −0.62; Figure 5). Campuses on lit land mainly raised the night radiance of residents already lit, while campuses on dark land moved more of their residents from unlit to lit. The campuses with at least 79.9% of the land 5–10 km around them lit held half of the residents with a rise above 5 nW $cm^{-2}$ $sr^{-1}$ and almost none of the residents who moved from unlit to lit (0.2%; Figure S1). At the dark end, the campuses with at most 22.5% of this land lit held half of the residents who moved from unlit to lit and few of the residents with a rise above 5 nW $cm^{-2}$ $sr^{-1}$ (4.7%). At both the residences already lit and those still unlit, part of the rise in night radiance was due to the brightening of the wider area around them. We removed this brightening from the rise at each residence in proportion to the brightening of the land 5–10 km from the campus boundary (Section 4.5). Of the residents who moved from unlit to lit, about half moved only because of the campus light (48.6%), and this percentage was higher in the United States and Europe (75% and 71%) than in Asia (45%). Around Asian campuses, the wider area brightened more as built-up land grew.[32,33] The same removal took out about half of the average rise at the residences already lit (51.1%) and about a quarter at those still unlit (26.7%). The rise that remained followed the rise within the campus boundary (Spearman 0.44, 95% CI 0.35–0.51) and was unrelated to the percentage of lit land around it (0.06, 95% CI −0.05 to 0.16). Counting each resident once, the campus light likely moved about 190,000 residents from unlit to lit and raised the night radiance of about 4.3 million residents already lit by more than 5 nW $cm^{-2}$ $sr^{-1}$.

## 2.3. Residential Night Light Burden

The campus light mainly raised the night radiance of urban residents and most residents who moved from unlit to lit lived in rural or peri-urban areas (Figure S2). Worldwide, 81.5% of the residents whom the campus light moved from unlit to lit lived in rural or peri-urban areas compared with 43.8% of the residents 5–10 km from the boundaries of the same campuses (difference 37.7 percentage points, 95% CI 25.4–48.8), and this held in North America, Asia, Europe and South America. The residents already lit with a rise above 5 nW $cm^{-2}$ $sr^{-1}$ from the campus light were no more rural than the residents 5–10 km from the campus boundary (11.1% compared with 11.5%). However, they were more rural in North America and less rural in Europe. Neither group was older than the residents 5–10 km from the campus boundary. The percentage aged 50 and over was no higher among the residents already lit with this rise (27.3% compared with 29.2% among the residents 5–10 km away), and the difference for the residents moved from unlit to lit included zero in every continent. Several reported associations of outdoor light at night with health rise fastest at low radiance.[9,16,34] The association with sleep problems became significant at 5.8 nW $cm^{-2}$ $sr^{-1}$ and rose rapidly up to 25.1 nW $cm^{-2}$ $sr^{-1}$.[34] Depression was more prevalent among rural adults aged 50 and over in England and Ireland at 2.8–11.7 nW $cm^{-2}$ $sr^{-1}$, and the risk of breast cancer rose linearly up to about 40 nW $cm^{-2}$ $sr^{-1}$ before flattening.[16,35] The residents whom the campus light moved from unlit to lit may face a larger rise in health risk than the residents already lit, because their night radiance was low before the campus light and then rose within the range in which these associations rise fastest (worldwide mean 2.5 nW $cm^{-2}$ $sr^{-1}$ in the baseline and 11.1 in the AI build-out period). In comparison, the residents already lit had received a high night radiance before the campus light, and their added light fell where the reported associations rise slowly or have flattened (40.6 and 55.3 nW $cm^{-2}$ $sr^{-1}$).

In the United States, the residents already lit with a rise above 5 nW $cm^{-2}$ $sr^{-1}$ from the campus light lived in tracts with more rented housing, a higher minority percentage and fewer residents aged 50 and over than the tracts 5–10 km from the campus boundary (Figure S3). Rented housing was 8.7 percentage points more common in these tracts. The same tracts were no poorer and no less educated, and the 95% CIs of the differences in poverty, income and education all included zero. In contrast, the US residents whom the campus light moved from unlit to lit lived in tracts with less rented housing, a lower minority percentage, less poverty and a median household income 19.0% higher than in the tracts 5–10 km away. By these measures, the campus light did not concentrate on poorer, less educated or older residents. The prevalence of short sleep was higher in the tracts of the residents already lit with this rise and lower in the tracts of the residents moved from unlit to lit (Supplementary Text S1). We also compared the two groups with the other residents within 2 km of the same campus, and the differences shrank (rented housing from 8.7 to 3.0 percentage points and median household income from 19.0% to 4.9%; Figure S3). The differences from the tracts 5–10 km away therefore most likely reflect where the campuses were built, and the location of a campus likely decided which residents received its light. Campuses in lit areas stood in tracts with more rented housing and a higher minority percentage, and such tracts receive more outdoor light at night across the United States.[36,37] The campus light there added to a night radiance that was already high (35.4 nW $cm^{-2}$ $sr^{-1}$ in the baseline and 50.6 in the AI build-out period). Campuses on dark land stood in rural and peri-urban tracts with mostly owner occupied housing and higher incomes, and the night radiance of the residents they moved from unlit to lit rose from 3.2 to 11.2 nW $cm^{-2}$ $sr^{-1}$.

## 2.4. Campus Setbacks from Populated Land

A setback of 2 km from populated land would have cut the number of residents with a rise above 5 nW $cm^{-2}$ $sr^{-1}$. Of the 606 lit campuses, only 90 (14.9%) stood at least 2 km from populated land (Section 4.5). By distance alone, 366 of the 606 lit campuses had at least one new location at least 2 km from populated land among the positions 1–5 km from the actual campus (Section 4.6), and most of them (349) had residents whose night radiance rose by more than 5 nW $cm^{-2}$ $sr^{-1}$ at the actual location. Moving each of the 349 campuses at least 2 km from populated land would have cut the number of residents with a rise above 5 nW $cm^{-2}$ $sr^{-1}$ by a median of 86.0% (25th–75th percentiles across campuses 56.4–96.9%; Figure 6). For example, moving the light of Meta’s Gallatin campus in Tennessee to a location 3.2 km from populated land would have cut the number of residents with a rise above 5 nW $cm^{-2}$ $sr^{-1}$ by almost nine tenths (from 336 to 43; Figure S4). As new campuses appear faster, their location would increasingly decide which residents their light reaches.

Of the 240 lit campuses that could not move 2 km from populated land, nearly all (231) had populated land within 2 km of every new location. The 240 campuses stood in more lit and more densely populated surroundings than the 366 campuses that could move (median lit land 5–10 km from the campus 73% compared with 28%, residents within 2 km 33,202 compared with 6,160 and distance to the nearest populated land 0.09 km compared with 0.70 km; Figure 6). Siting studies of data centers have favored metropolitan areas, and a suitability study for Texas ranked the Dallas, Austin, Houston and San Antonio metropolitan areas as the most suitable locations.[1,38] A 2 km setback would seldom be possible in the lit cores of such areas, and campuses there could instead reduce their light with shielded fixtures and by switching off perimeter lighting overnight.[39] However, these practices can only treat light that already reaches residences, while a setback prevents the campus light from reaching them. A setback would likely cut the number of residents with a rise above 5 $nW\ cm^{-2}\ sr^{-1}$ by more than half at proposed sites with land at least 2 km from populated land nearby. A minimum distance from populated land could be considered alongside energy access and land availability before a new data center campus is built.

## 3. Limitations

Two limitations of this study concern the dating of campus operation and the resolution of the VIIRS pixels. First, the onset of a campus may mark its construction lighting before it began operating. An onset dated too early may change the yearly count of new campuses and the split of the added night radiance between new and existing campuses. The comparison of the baseline, the pre-build-out year and the AI build-out period does not use the onset and is likely little affected. Second, the rise in radiance within a campus boundary is read from VIIRS pixels of about 21 ha (the median campus covers 34 ha), and the pixels also carry light from adjacent land.[20] The light from adjacent land may enlarge the yearly additions of night radiance attributed to campuses next to newly built-up land. The removal of the brightening of the wider area may also miss new lighting of built-up land within 2 km of a campus and count it as campus light at the residences.

# Figures

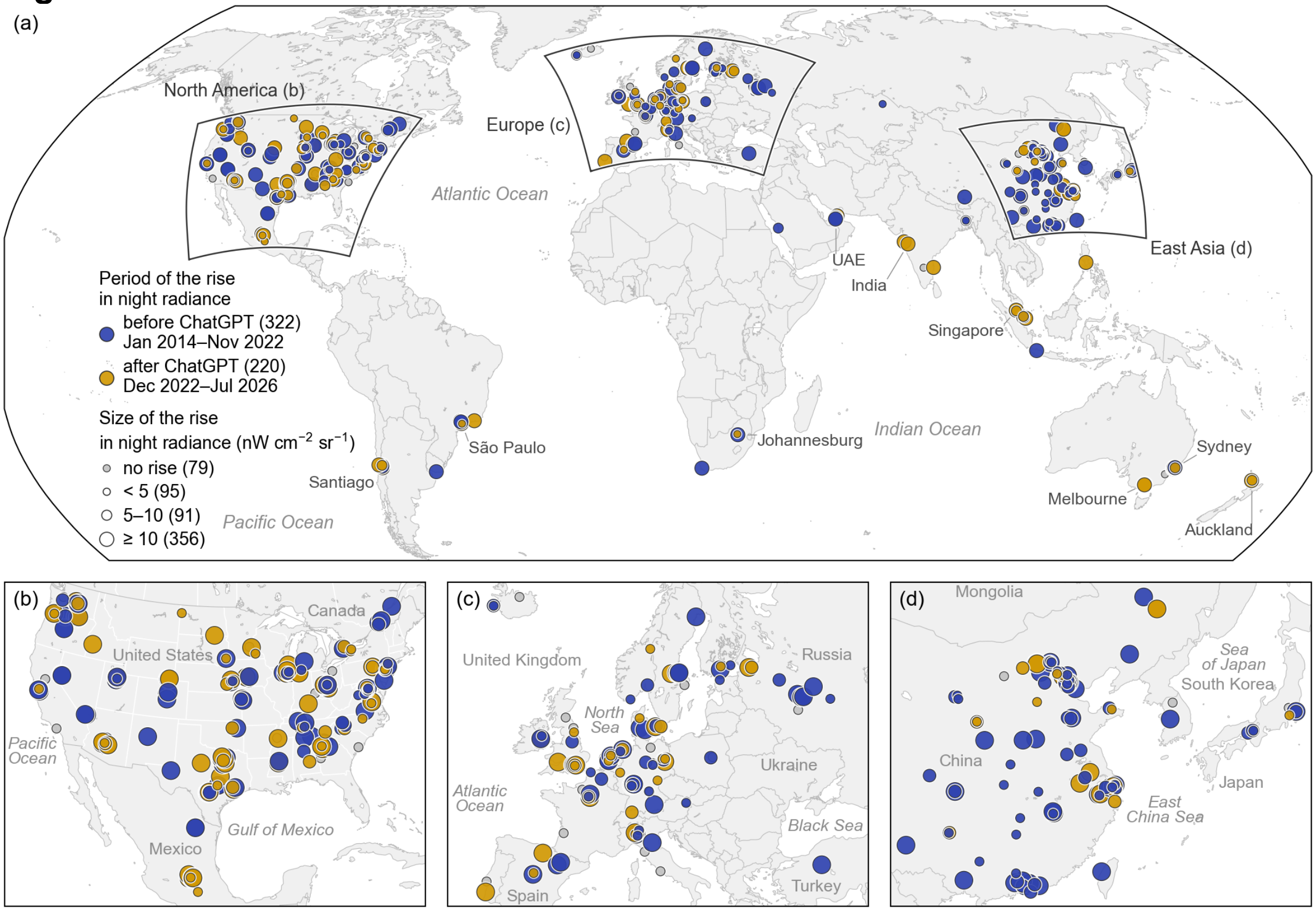

**Figure 1.** (a) Map of the 621 data center campuses of the inventory. Outlines in (a) mark the areas enlarged in (b) North America, (c) Europe and (d) East Asia. Circle color shows the period with the larger part of the rise in night radiance within the campus boundary, January 2014–November 2022 (indigo, n = 322) or December 2022–July 2026 (gold, n = 220). Gray circles mark the 79 campuses with no rise. Circle size shows the rise in night radiance.

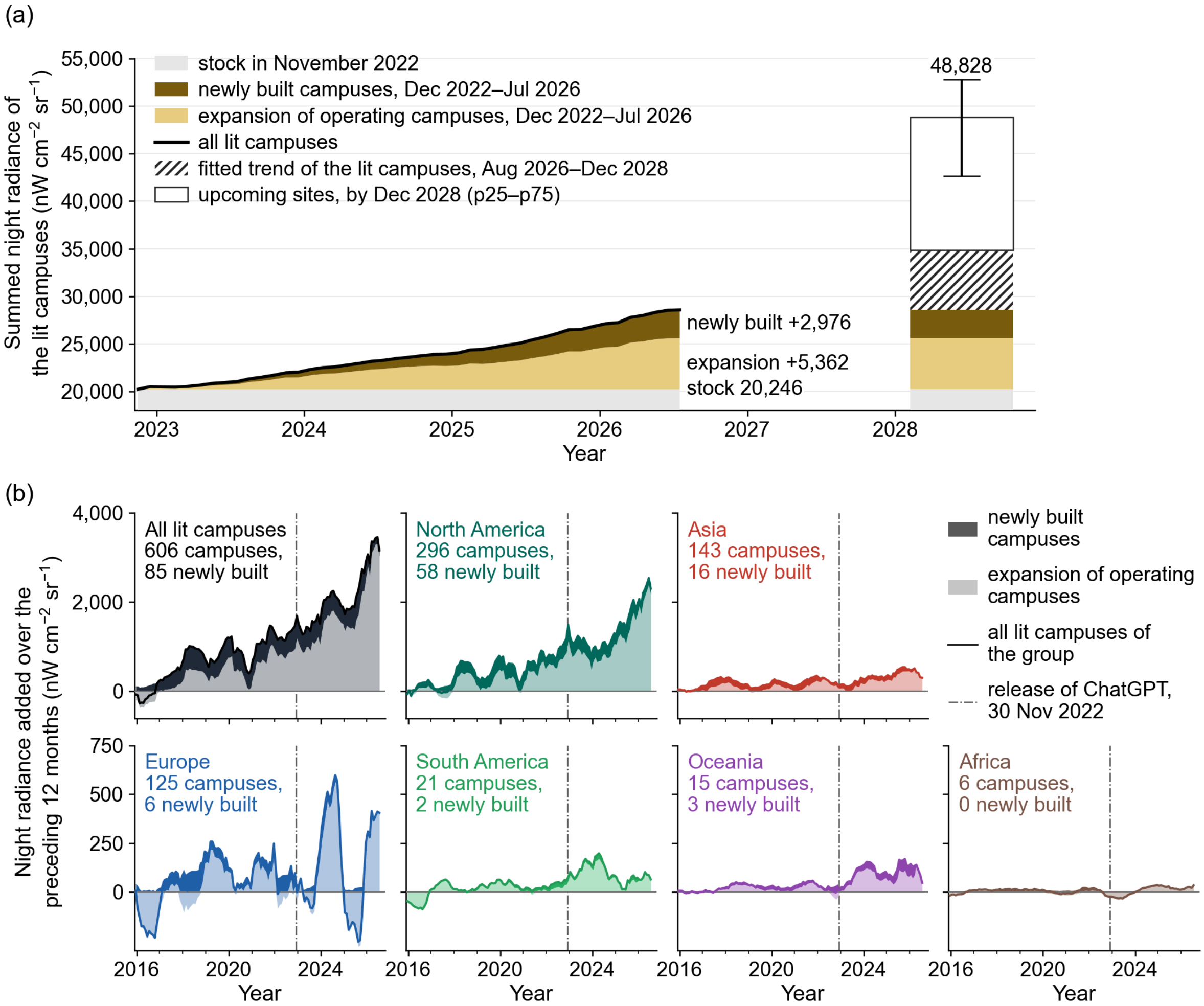

**Figure 2.** (a) Summed night radiance within the boundaries of the 606 lit data center campuses from November 2022 to July 2026. The bar in 2028 adds the fitted trend and the expected rise of the upcoming sites (the 520 campuses under construction, planned or announced), with whiskers at the 25th–75th percentiles. (b) Yearly addition of night radiance within the boundaries of all lit campuses and of the lit campuses of each continent from 2016 to July 2026, split into the expansion of operating campuses (light) and newly built campuses (dark, not yet operating at the start of each 12 months).

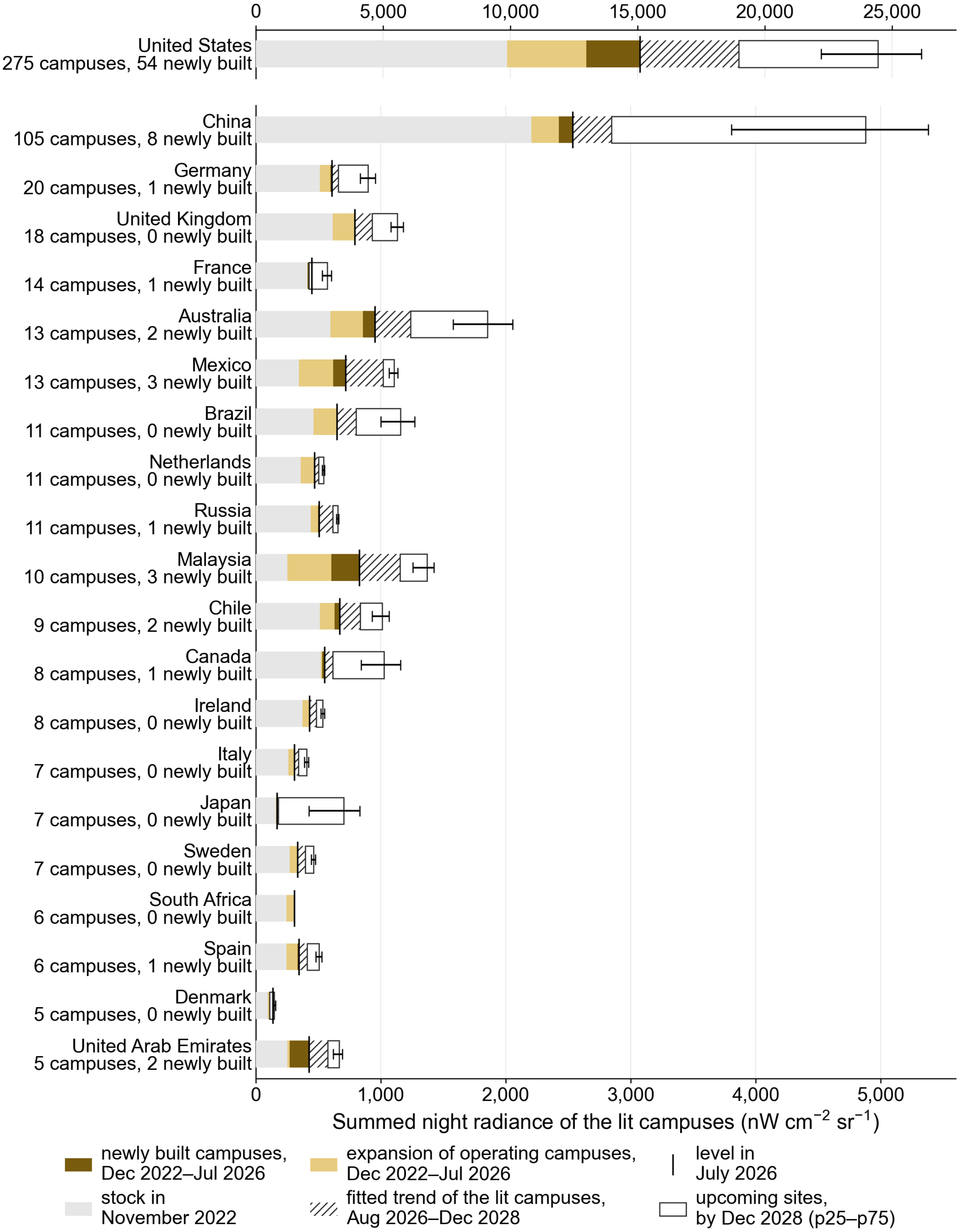

**Figure 3.** Summed night radiance within the boundaries of the lit data center campuses in the 21 countries with at least 5 lit campuses (Table S1), with the United States on its own axis. Newly built campuses had an onset after November 2022, and upcoming sites are the campuses under construction, planned or announced.

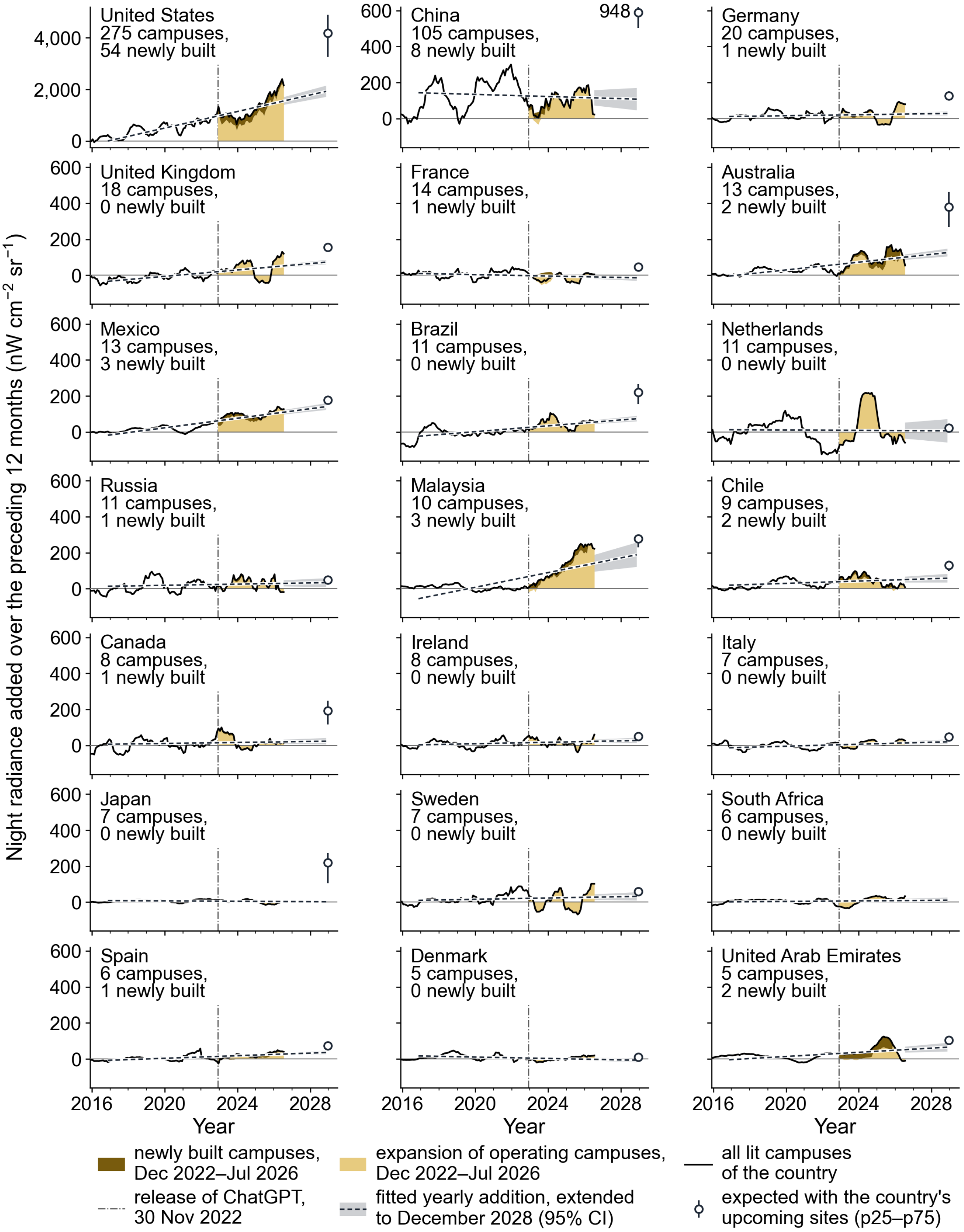

**Figure 4.** Yearly addition of night radiance within the boundaries of the lit data center campuses in the 21 countries with at least 5 lit campuses (Table S1) from 2016 to July 2026. The dashed line with the gray band shows the fitted yearly addition extended to December 2028 with its 95% CI. Open circles mark the yearly addition expected with the upcoming sites of each country, with whiskers at the 25th–75th percentiles. The United States has its own scale. Newly built campuses had an onset after November 2022, and upcoming sites are the campuses under construction, planned or announced.

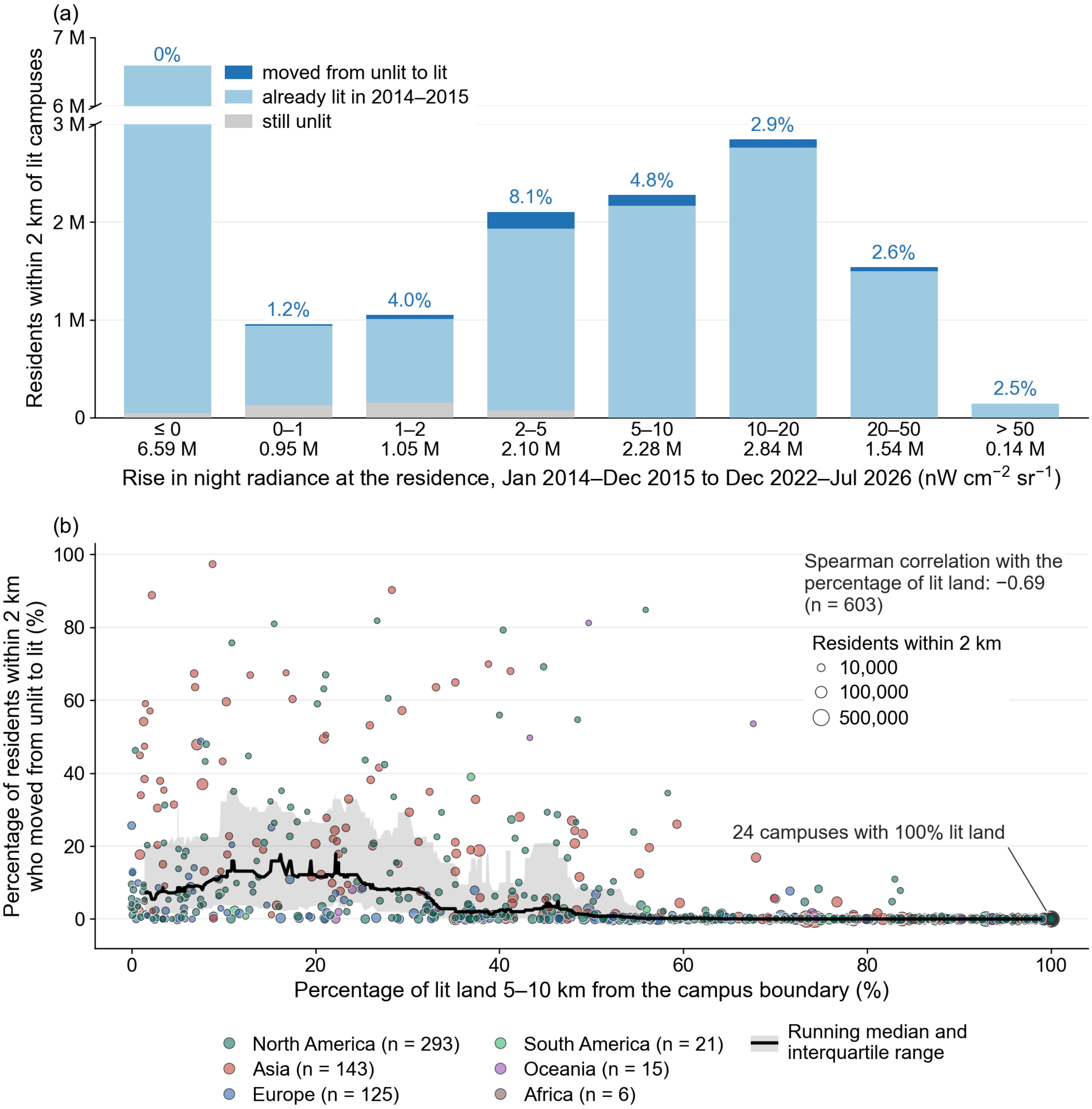

**Figure 5.** (a) Residents within 2 km of the 606 lit data center campuses by the rise in night radiance. The number under each bar is its residents in millions and the percentage above each bar is the percentage of these residents who moved from unlit to lit. (b) Percentage of residents within 2 km who moved from unlit to lit against the percentage of lit land 5–10 km from the campus boundary in the baseline (January 2014–December 2015), for the 603 lit campuses with residents.

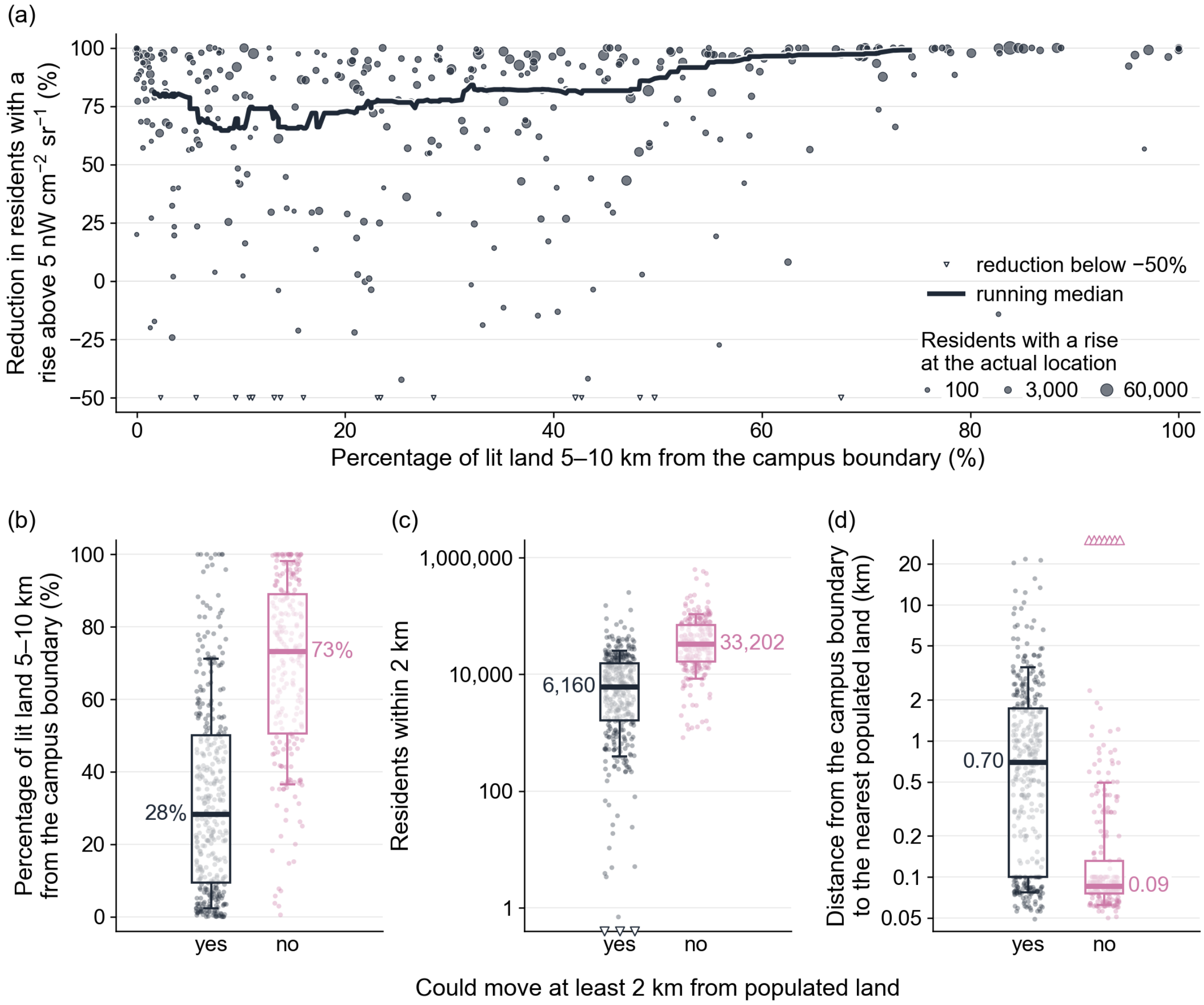

**Figure 6.** (a) Reduction in the number of residents with a rise above 5 nW $cm^{-2}$ $sr^{-1}$ if each data center campus were at least 2 km from populated land. The horizontal axis shows how lit the surroundings of each campus were, as the percentage of lit land 5–10 km from the campus boundary in the baseline (January 2014–December 2015). (b–d) Comparison of the 366 lit campuses that could move at least 2 km from populated land (yes) with the 240 that could not (no) in (b) the percentage of lit land 5–10 km from the campus boundary, (c) the residents within 2 km and (d) the distance from the campus boundary to the nearest populated land.

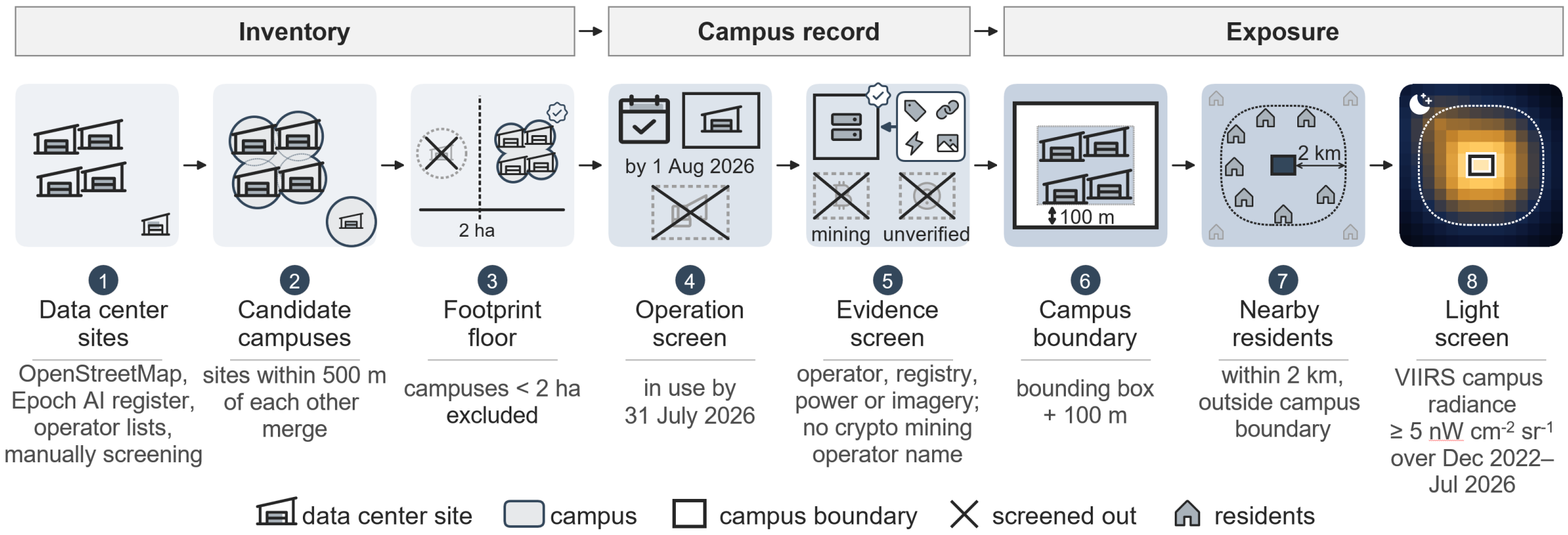

**Figure 7.** Schematic of the steps that built the campus inventory (1–3), the campus record (4–5) and the exposure of the residents around each campus (6–8).

# 4. Methods

## 4.1. Global Data Center Campus Inventory

We collected data centers worldwide from four sources that we retrieved by 14 November 2026 and kept the operating campuses large enough to produce substantial night light (Table S3). OpenStreetMap held 4,788 sites tagged as data centers and 649 sites identified by a data center name.[21,40] The Epoch AI register listed 93 AI data centers and dated their actual or projected first operation.[18] Twelve hyperscale operators run large cloud and AI data centers, and the published locations of their data centers gave 252 sites.[1,22] The site lists and announcements published by other data center operators gave 930 further sites. We also manually identified 16 further unlisted sites inside five of the ten government designated data center clusters on Landsat 8 Operational Land Imager and Copernicus Sentinel-2 MultiSpectral Instrument imagery.[23,24,41] We then checked every located data center site on these true-color satellite images and kept a site only where data center halls were visible.

We joined the 6,728 sites of the four sources whose centers lay within 500 m of each other into 3,286 candidate campuses (Figure 7). Each candidate campus needed a mapped area of at least 2 ha, because a VIIRS pixel covers about 21 ha and a candidate campus under a tenth of that area adds too little night light to stand out within it. This floor left 829 candidate campuses and removed 2,457 smaller ones, such as telecom rooms and single small buildings. We then kept 621 candidate campuses operating by 31 July 2026 with operator, registry, power infrastructure or imagery evidence and without the name of a crypto mining operator as the data center campuses of this study.[18,42] The other 208 candidate campuses included 118 that were not yet operating and 90 that were not data centers, lacked evidence or belonged to another campus (Table S3). The original outlines of the 621 campuses cover their buildings or their sites, but the lit yards, plant and perimeter lighting of a campus extend beyond them. We therefore padded the bounding box of each campus’s outlines by 100 m and used this box as the campus boundary. We also listed 520 campuses under construction, planned or announced and used them to estimate future light (Supplementary Text S2). They were drawn from the 118 candidate campuses and sites of the Epoch AI register and the operator lists that were not yet operating.

## 4.2. Night Radiance

Night radiance was obtained from the monthly VIIRS Nighttime Lights composites of the Earth Observation Group.[20,25,26] Each composite averages the nights without cloud in one month observed by the low-light band of VIIRS aboard the Suomi National Polar-orbiting Partnership satellite, on a grid of about 460 m at the equator. We used the stray light corrected composites of January 2014–July 2026.[27,43] This version keeps more summer months at high latitudes than the uncorrected version.[25] Pixels in months with cloud on every night still appear in these composites as zero radiance.[27] We removed them to prevent a missing observation from reading as darkness. Snow also distorts the winter radiance at high latitudes, because it reflects lamp light upward and makes snowy winters brighter than winters without snow.[44] To keep winters comparable, we removed the months in which more than half of the valid nights within a campus boundary were flagged as snow in the daily Black Marble product.[44,45] The radiance of pixel $p$ of campus $i$ in each window $w$ was then the mean of its remaining months:

$$\bar{R}_{ipw} = \frac{1}{|M_{ipw}|} \sum_{m \in M_{ipw}} R_{pm} \quad (1)$$

where $R_{pm}$ is the radiance of pixel $p$ in month $m$ and $M_{ipw}$ is the set of the remaining months of pixel $p$ of campus $i$ in window $w$. Every pixel kept at least one such month in each window. Removing the snow months raised the lowest yearly addition of the 125 European campuses from −543 to −255 nW $cm^{-2}$ $sr^{-1}$ and changed the trend in the yearly addition from 236 to 240 nW $cm^{-2}$ $sr^{-1}$ per year (Figure S5).

## 4.3. Population Health Data

We assigned each resident the night radiance over their residence with the 2020 WorldPop grid not constrained to built-up land.[28–30] The grid gives persons per 100 m cell estimated from census totals and can also place people on data center buildings.[30] We left out the people inside campus boundaries, and the counts cover only the residences around each campus. We treated cells with at least 10 persons as populated land and used them to measure the setback and to place the alternative locations. We then described the areas in which the residents lived with the Global Human Settlement Layer (GHSL). We placed each resident in a rural, peri-urban or urban area with its 1 km Degree of Urbanisation classes for 2020.[46] We also took the percentage of residents aged 50 and over from the 1 km WorldPop age structure for 2020.[47,48]

In the United States, we described the census tracts of the residents with eight variables from the 2018–2022 tables of the American Community Survey (ACS), joined to the 2020 census tracts.[49,50] They were the median household income, the poverty rate, the percentage of adults aged 25 and over with a bachelor’s degree or higher, the unemployment rate, the percentage of residents in a racial or ethnic minority (all residents except non-Hispanic White residents), the percentage of residents aged 50 and over, the percentage of housing units occupied by renters and the percentage of housing in buildings with 10 or more units. The unemployment rate, the minority percentage and the percentage of housing in buildings with 10 or more units were obtained from the 2022 Social Vulnerability Index (SVI) of the Centers for Disease Control and Prevention (CDC) and the Agency for Toxic Substances and Disease Registry, which compiles them from the same ACS.[51] The prevalence of short sleep in each tract (adults aged 18 and over sleeping less than 7

h) was obtained from the 2024 release of the Population Level Analysis and Community Estimates (PLACES) of the CDC and is a model estimate from the 2022 Behavioral Risk Factor Surveillance System.[52–55]

### 4.4. Timing and Brightness of Campus Night Light

We compared the monthly night radiance within each data center campus boundary across three windows to separate the light added by each campus before and after the AI build-out. The baseline (January 2014–December 2015) preceded the growth of data center electricity use from 2017.[1,4] The pre-build-out year (December 2021–November 2022) was the 12 months before the public release of ChatGPT on 30 November 2022.[5] The AI build-out period (December 2022–July 2026) ran from the first month after the release of ChatGPT to the end of the light record.[1,18] We measured every campus of the inventory in the same three windows, including campuses that opened before 2014. These older campuses already emitted light in the baseline, and their rise from the baseline leaves out that light and counts only what they added afterward. We counted a campus as lit when its mean radiance over the AI build-out period reached 5 nW $cm^{-2}$ $sr^{-1}$ (the lit level).[31]

With the three windows and the lit level defined, we then estimated when and how much night light the data center campuses added. We averaged the monthly night radiance of all pixels within a campus boundary and kept the months that were not snow months and for which the composite recorded at least one night without cloud per pixel on average.[27] First, we dated the month in which the light of each campus first rose well above its baseline (its onset). This was the first month after the baseline in which the campus radiance reached both 5 nW $cm^{-2}$ $sr^{-1}$ and three times its baseline mean and stayed there for 3 months. The 3 months exclude brief light, such as temporary construction lighting or a single noisy month.[56] For a campus still unlit in the baseline, the onset therefore marks when it began to light and is a proxy for when it entered service. In contrast, a campus already lit in 2014–2015 reached its onset only when its radiance tripled, most likely through a large expansion. Second, across all campuses, we tested whether the light added each year grew from 2016 to July 2026. The level of year $Y$ was the summed 12-month mean radiance within the boundaries of the lit campuses from December of the previous year to November of year $Y$. With this definition, the 12 months of 2022 ended with the release of ChatGPT. The difference between the levels of consecutive years was the yearly addition. We fitted the levels of 2015–2025 and of the latest 12 months by ordinary least squares with a trend in the yearly addition:

$$L_t = \mu(t) + \varepsilon_t, \qquad \mu(t) = \alpha + a\,t + b\,t(t+1)/2 \quad (2)$$

where $L_t$ is the level of the 12 months ending at $t$, $\mu(t)$ is the fitted level, $\varepsilon_t$ is the error and $t$ is the number of months after November 2022 divided by 12 ($t = 0$ for the level of 2022). The fitted levels one year apart differ by $\mu(t) - \mu(t-1) = a + b\,t$. The coefficient $a$ is the fitted yearly addition of 2022, $b$ is the trend in the yearly addition and $\alpha$ is the fitted level of 2022. The 8 months of 2026 in the record do not make a full year. We therefore added the latest 12 months (August 2025–July 2026) at $t = 44/12$. Their yearly addition was their level minus the level of the 12 months before them (August 2024–July 2025). The level of the latest 12 months shares August–November 2025 with the level of 2025. We repeated the fit with 12 levels that share no month (the 12 months to July of 2015–2026) to check whether the shared months changed the trend. The trend in the yearly addition was nearly the same in this fit (236 $nW\ cm^{-2}\ sr^{-1}$ per year, 95% CI 196–275) as in the fit of Equation 2 (240, 95% CI 202–277).

We also estimated the light that the campuses under construction, planned or announced would add. We gave each of these campuses the mean rise in radiance of the campuses in its group with an onset in the AI build-out period. Because data center delivery typically takes one to two years, we counted this light as added by December 2028 (Supplementary Text S2).[3] Last, we measured how far the light added at each lit campus reached beyond its boundary. We traced this light outward by averaging the rise in night radiance from the baseline to the AI build-out period in distance zones from the campus boundary to 5 km (Supplementary Text S3). Part of the rise in each zone was due to the brightening of the wider area. We therefore subtracted from each zone the rise expected had it brightened in the same proportion as the 5–10 km surroundings. The light of the data center campus ended at the first zone whose remaining rise fell below 1 $nW\ cm^{-2}\ sr^{-1}$. A smaller rise from the campus cannot be distinguished from the background radiance of unlit land (Figure S6).[25]

## 4.5. Residential Night Light Around Campuses

To relate each data center campus to the residents around it, we measured the percentage of lit land around it and its setback from the nearest residents. The percentage of lit land measured how lit the surroundings of a campus were before the build-out, as the percentage of land 5–10 km from the campus boundary with a baseline radiance of at least 5 $nW\ cm^{-2}\ sr^{-1}$ (Figure S7). A low percentage of lit land marks a campus built on dark land, and more of its nearby residents may still have lived on unlit land. The setback measured how close the nearest residents lived. It was the distance from the campus boundary to the nearest populated land outside it. We counted residents within 2 km of the campus boundary, because the light of most lit campuses ended within this distance (57.4%, median 1.5 km), and the rise at residences was also hard to separate from new lighting of other sources beyond 2 km. For each resident within 2 km, we then recorded how the night radiance at the residence changed from the baseline to the AI build-out period. We counted the residents whose radiance rose by more than 5 $nW\ cm^{-2}\ sr^{-1}$, both at residences already lit and at those still unlit in the baseline. A resident moved from unlit to lit when this radiance was below 5 $nW\ cm^{-2}\ sr^{-1}$ in the baseline and at or above it in the AI build-out period. We described two groups of residents to show who received the campus light. The two groups were the residents already lit whose night radiance the campus light raised by more than 5 $nW\ cm^{-2}\ sr^{-1}$ and the residents whom the campus light moved from unlit to lit. We compared each group with the other residents within 2 km of the same campus and with the residents 5–10 km from its boundary. To separate the campus light from the brightening of the wider area, we also computed the radiance each residence would have reached without the campus. It was the baseline radiance of the residence multiplied by the ratio of the AI build-out to the baseline radiance of the land 5–10 km from the campus boundary. A resident who moved from unlit to lit was attributed to the campus only when this radiance stayed below 5 $nW\ cm^{-2}\ sr^{-1}$. For the confidence intervals, we used 2,000 bootstrap draws of campuses and drew campuses that share residents as one unit.[57,58]

## 4.6. Residential Night Light Burden and Campus Setbacks

We described the two groups of residents by the areas in which they lived. Worldwide, we assigned each resident the Degree of Urbanisation class of the GHSL and the WorldPop age structure at the residence (Supplementary Text S4).[46–48] From these layers we computed the percentage of each group living in rural or peri-urban areas and the percentage aged 50 and over. At each campus, we computed the difference between the mean of each group and the mean of the residents 5–10 km from the campus boundary. We then averaged the differences across all lit campuses and across the lit campuses of each continent with the residents of the group as weights. This comparison shows how the residents who received the campus light differed from the residents of the surroundings. In the United States, we also assigned each resident the ACS and SVI variables and the PLACES prevalence of short sleep for the census tract of the residence.[49,51,52] We repeated the US comparison with the other residents within 2 km of the same campus to show how the two groups differed from the residents near the same campus. The 95% confidence intervals of the differences were estimated with the same 2,000 bootstrap draws of campuses.

We tested how much the proposed setbacks between data centers and residences would reduce night light exposure.[2] We placed the same data center campus farther from populated land and recounted the residents exposed to its night light.[59] We took the light footprint of each lit campus as the cells within 2 km of it with a rise of more than 5 nW $cm^{-2}$ $sr^{-1}$. We then moved this footprint, together with the campus boundary, to every position 1–5 km from the actual campus in steps of one 100 m cell (Supplementary Text S5). The moved footprint carried only the rise of the actual campus from the baseline to the AI build-out period. The count at a new location therefore depended only on the residents under the moved footprint and not on the radiance of the new land. We kept new locations whose baseline radiance within the moved boundary was no higher than that within the actual boundary, to avoid placing a campus on land brighter than the land it occupied. At each new location, we counted the residents whose night radiance the moved footprint would raise by more than 5 nW $cm^{-2}$ $sr^{-1}$. For each lit campus, we then kept the new locations at least 2 km from populated land. The median of their counts gave the number of these residents under a 2 km setback. We repeated this for setbacks of 0.5, 1 and 3 km (Table S4). Comparing this median with the number of these residents at the actual campus gave the reduction that each setback would bring at each campus.

## Data availability

The data produced in this study will be made publicly available at Zenodo upon publication (https://doi.org/10.5281/zenodo.24789510). The data include the inventory of the operating data center campuses with their boundaries, the monthly night radiance of each campus and the number of residents within 2 km of each campus. All other data used in this study are publicly available from their providers. OpenStreetMap data are available through the Overpass API.[21,40] The register of AI data centers is available from Epoch AI.[18] The site lists and announcements of data center operators are available on the web pages of the operators.[22] Landsat 8 imagery is available from the US Geological Survey.[23] Sentinel-2 imagery is available from the European Space Agency.[24] The monthly VIIRS Nighttime Lights composites are available from the Earth Observation Group.[27] The daily Black Marble product is available from NASA.[44,45] The population grid and the age structure are available from WorldPop.[28,47,48] The Degree of Urbanisation classes of the Global Human Settlement Layer are available from the Joint Research Centre of the European Commission.[46] The American Community Survey tables and the census tract boundaries are available from the US Census Bureau.[49,50] The Social Vulnerability Index is available from the CDC and the Agency for Toxic Substances and Disease Registry.[51] The PLACES estimates are available from the CDC.[52]

## Code availability

The code used in this study will be made publicly available at Zenodo together with the data.

## Acknowledgments

This work was supported by startup funds from the School of Public Health at the University of Texas Health Science Center at Houston.

## Author contributions

Conceptualization: EX. Methodology: ZC, EX, QX, HF. Formal analysis: ZC. Investigation: ZC. Data curation: ZC. Visualization: ZC. Validation: YL, YH. Supervision: YL, YH. Writing – original draft: ZC, EX. Writing – review & editing: EX, YL, YH, HF.

## Competing interests

The authors declare that they have no competing interests.

## Supplementary Information

### Supplementary Text S1. Census tracts of the US residents who received the campus light

Compared with the tracts 5–10 km from the campus boundary, the unemployment rate was lower in the tracts of the US residents already lit with a rise above 5 nW $cm^{-2}$ $sr^{-1}$ from the campus light (4.2% compared with 4.8%; difference −0.6 percentage points, 95% CI −1.0 to −0.1; Figure S3). In the tracts of the US residents whom the campus light moved from unlit to lit, the difference included zero (4.2% compared with 4.4%; difference −0.1 percentage points, 95% CI −0.5 to 0.3). Buildings with 10 or more units held more of the housing in the tracts of the residents already lit with this rise (22.7% compared with 15.8%; difference 6.9 percentage points, 95% CI 2.7–12.0) and less in the tracts of the residents moved from unlit to lit (4.1% compared with 9.7%; difference −5.6 percentage points, 95% CI −6.9 to −3.8). The prevalence of short sleep was higher in the tracts of the residents already lit with this rise (36.5% compared with 35.6%; difference 0.8 percentage points, 95% CI 0.3–1.3) and lower in the tracts of the residents moved from unlit to lit (34.6% compared with 35.3%; difference −0.8 percentage points, 95% CI −1.2 to −0.4). PLACES estimates this prevalence with a model from the demographic composition of each tract, and the two differences therefore describe the tracts in which the residents lived and do not measure an effect of the campus light on sleep.[52] Compared with the other residents within 2 km of the same campus, the differences were smaller (Figure S3). For the residents already lit with this rise and for the residents moved from unlit to lit, they were −0.3 (95% CI −0.6 to 0.0) and 0.0 percentage points (95% CI −0.4 to 0.3) in the unemployment rate, 2.3 (0.4–4.8) and −2.4 (−4.1 to −1.0) in housing in buildings with 10 or more units and 0.2 (0.0–0.5) and −0.5 (−0.8 to −0.2) in the prevalence of short sleep.

## Supplementary Text S2. Radiance expected from the campuses not yet operating

We counted the 520 campuses under construction, planned or announced by joining sites within 2 km of each other into one campus. They came from the 118 candidate campuses in Table S3, 3 further campuses of the Epoch AI register and 402 further campuses of the operator lists, less 3 candidate campuses joined to a neighboring candidate campus. Each campus took the mean rise in radiance of the campuses in its group with an onset in the AI build-out period, because the rise of these 85 campuses approximates the radiance that a campus adds when it begins to operate. The mean rise was 29.6 nW $cm^{-2}$ $sr^{-1}$ in the United States (54 campuses), 30.8 in Asia (16) and 13.4 in Europe (6). The other four groups held too few such campuses for a mean of their own (0–4 each) and took the mean of all 85 (29.4). The 520 campuses together would add 13,977 nW $cm^{-2}$ $sr^{-1}$ (Figure 2). This estimate may overstate the radiance, because announced campuses may not be built and operator sites may repeat other campuses.

## Supplementary Text S3. Distance reached by the campus light

We traced the campus light in distance zones 500 m wide, and the light ended at the inner edge of the first zone whose remaining rise fell below 1 nW $cm^{-2}$ $sr^{-1}$ (Section 4.4). We checked the proportion used for the expected rise on the land just outside the zones. With the proportion taken from the land 6–10 km from the campus boundary, the expected rise of the land 5–6 km away had a Pearson correlation of 0.84 with its observed rise across the 606 lit campuses (root mean square error 3.19 nW $cm^{-2}$ $sr^{-1}$, mean bias −1.39 nW $cm^{-2}$ $sr^{-1}$). The light ended within 0.5 km at 207 campuses, within 1 km at 272 campuses and within 2 km at 348 campuses (Figure S6). The zones stopped at 5 km, because the land 5–10 km from the campus boundary gave the expected rise and campus light beyond 5 km therefore cannot be separated from the light that other sources added to this land. At 167 campuses (27.6%), the light had not ended by 5 km, and these campuses entered the median distance as 5 km. The median distance was 2.5 km in North America, 0.5 km in Europe and 1.0 km in Asia.

## Supplementary Text S4. Layers describing the areas where residents lived

Each populated 100 m cell took the value of the layer cell that contains its center (Sections 4.3 and 4.6). Rural or peri-urban areas comprised classes 11–13 (very low density rural, low density rural and rural cluster) and 21 (suburban or peri-urban) of the GHSL Degree of Urbanisation.[46] The percentage of residents aged 50 and over was summed from the age bands of the 1 km WorldPop age structure for 2020.[47,48]

## Supplementary Text S5. Moving the light footprint to new locations

We computed the number of residents with a rise above 5 nW $cm^{-2}$ $sr^{-1}$ under every offset of the light footprint at once, as the cross correlation of the population grid with the footprint (Section 4.6). The cross correlation used a fast Fourier transform on a grid padded with zeros, and cells moved off the grid therefore counted no residents.[60] In every run, the result matched a direct shift and sum at three offsets, with a rounding error below 0.001 residents. The median cut in the number of residents with a rise above 5 nW $cm^{-2}$ $sr^{-1}$ across campuses rose from 59.6% under the 0.5 km setback to 73.2% under 1 km, 86.0% under 2 km and 86.5% under 3 km (Table S4), while the number of lit campuses with a new location fell from 565 under the 0.5 km setback to 256 under the 3 km setback.

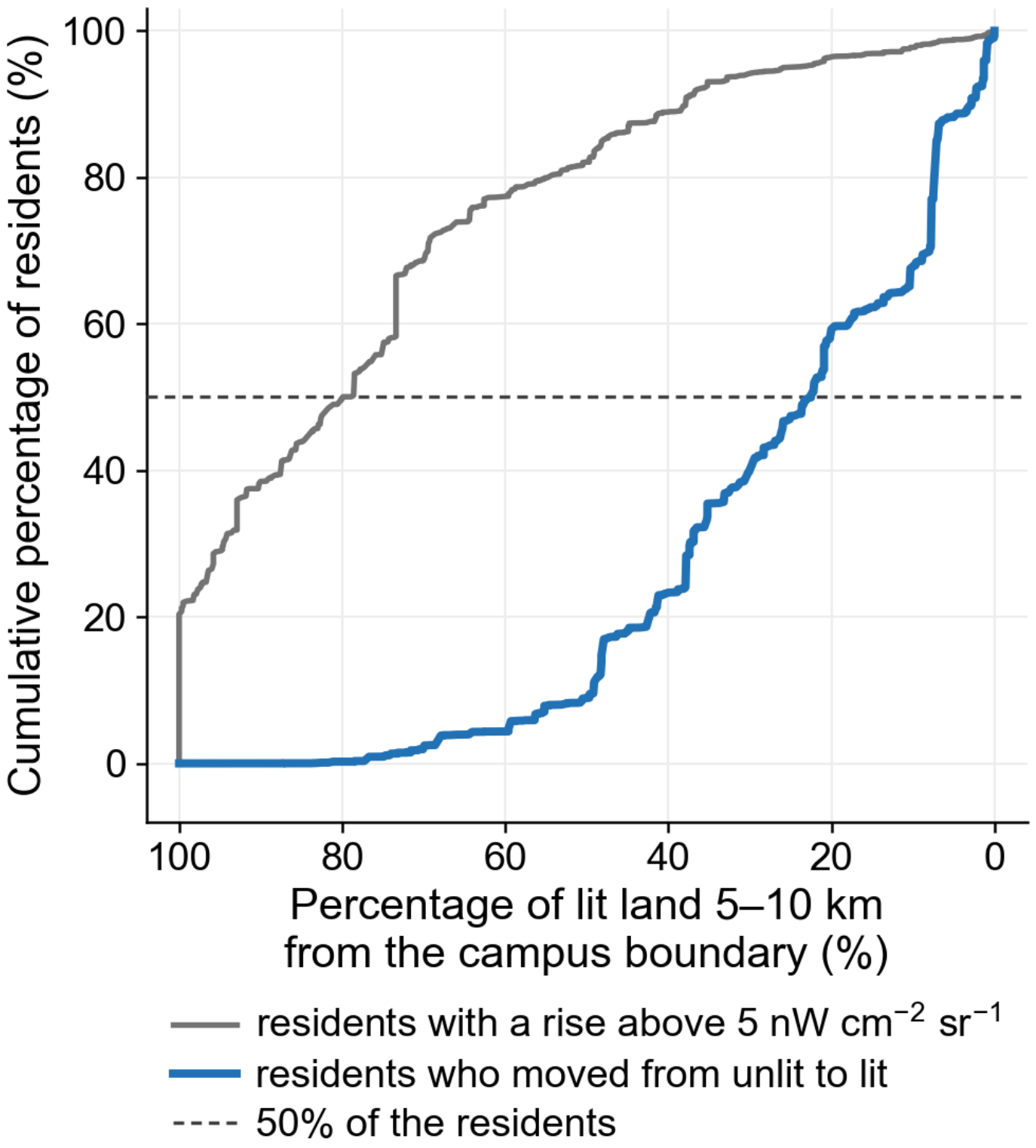

**Figure S1.** Cumulative percentage of the residents with a rise above 5 nW $cm^{-2}$ $sr^{-1}$ (gray) and of the residents who moved from unlit to lit (blue) within 2 km of the 606 lit campuses, with the campuses ordered from the largest to the smallest percentage of lit land 5–10 km from the campus boundary in the baseline. The dashed line marks 50% of the residents.

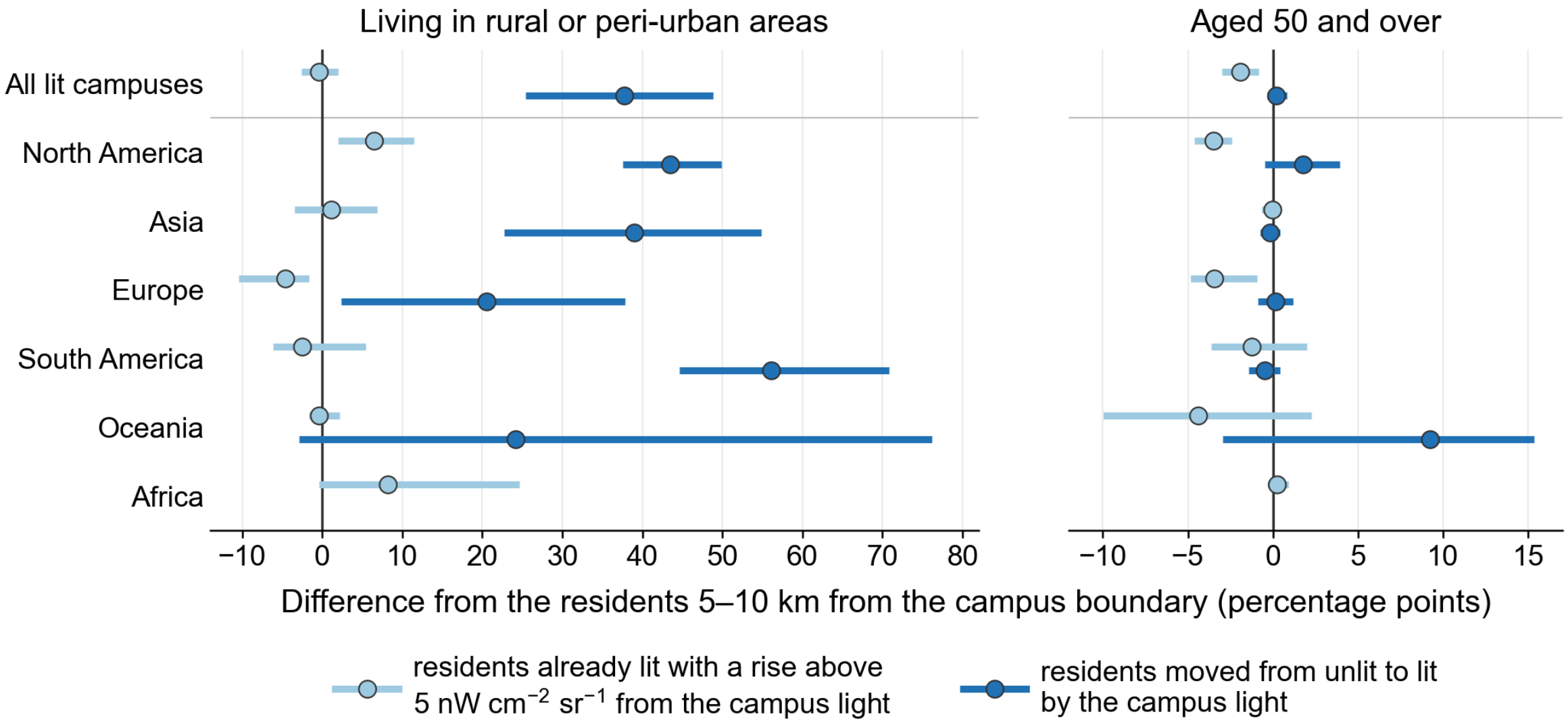

**Figure S2.** Difference between the residents who received the data center campus light and the residents 5–10 km from the campus boundary in the percentage living in rural or peri-urban areas (left) and the percentage aged 50 and over (right), for all 606 lit campuses and by continent, with 95% confidence intervals. The residents moved from unlit to lit in Africa lived around only 2 campuses and are not shown.

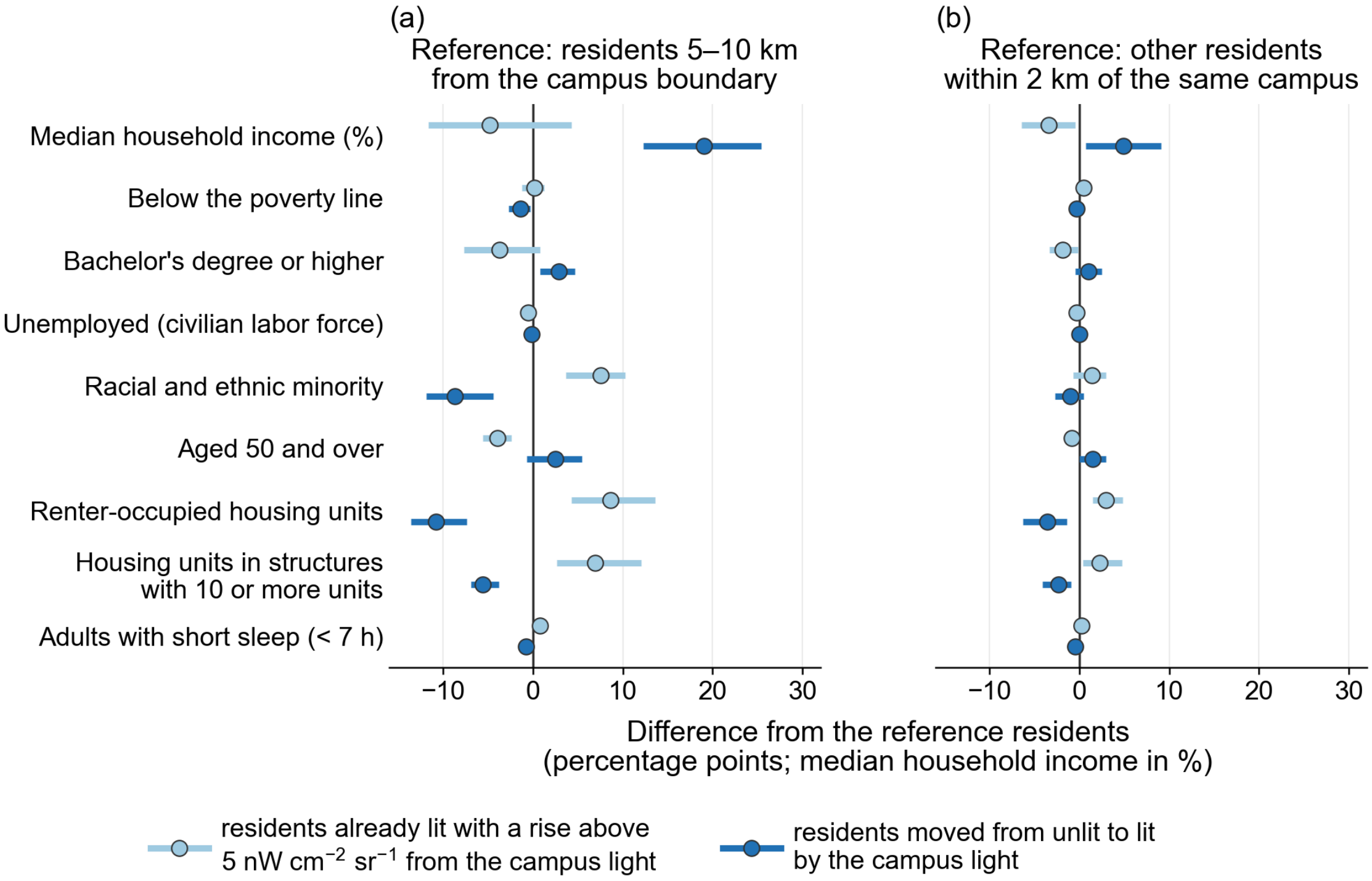

**Figure S3.** Difference between the census tracts of two groups of US residents within 2 km of the 275 lit campuses in the United States and the tracts of (a) the residents 5–10 km from the same campus boundaries and (b) the other residents within 2 km of the same campuses, with 95% confidence intervals. The two groups are the residents already lit with a rise above 5 nW $cm^{-2}$ $sr^{-1}$ from the campus light (light blue) and the residents whom the campus light moved from unlit to lit (blue). The estimates cover the 256 campuses with residents of the first group and the 186–188 campuses with residents of the second group. Median household income is shown as a relative difference in %, and the other rows are in percentage points. The last row is the PLACES prevalence of short sleep among the adults of the tracts.[52]

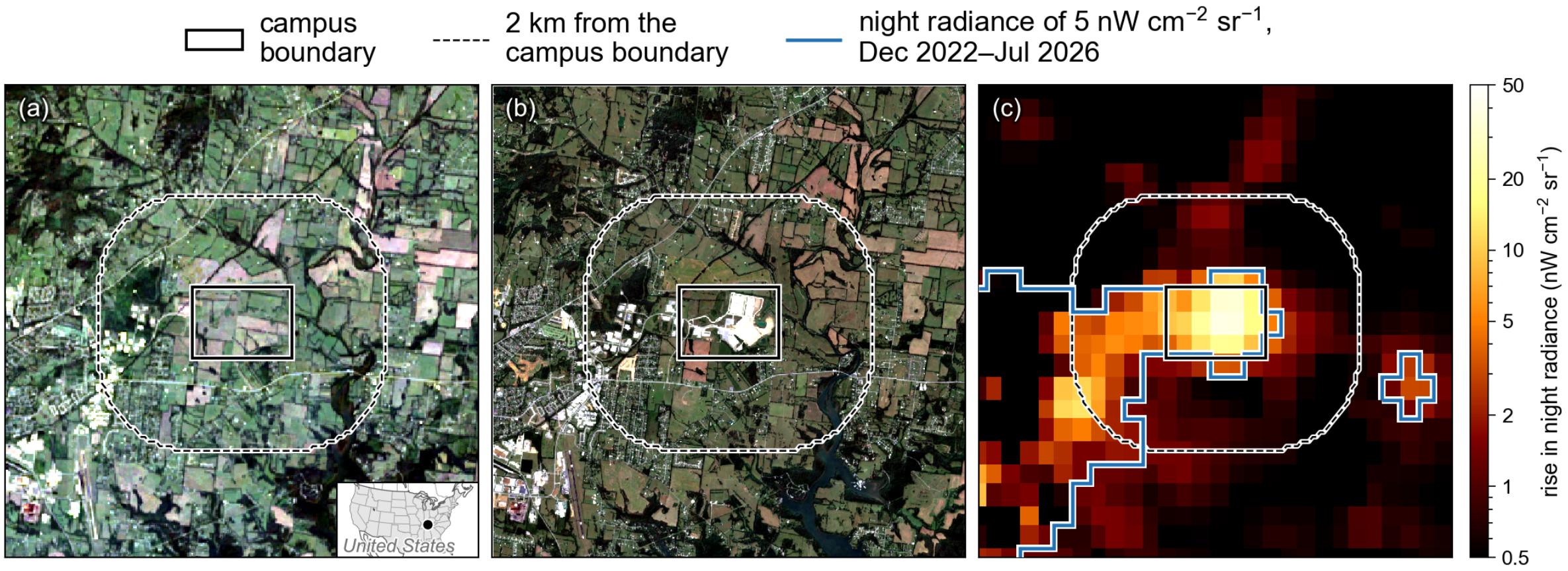

**Figure S4.** Meta’s Gallatin data center campus in Tennessee. (a) True-color Landsat 8 composite of January 2014–December 2015.[23] (b) True-color Sentinel-2 composite of January 2024–December 2025.[24] (c) Rise in night radiance from the baseline (January 2014–December 2015) to the AI build-out period (December 2022–July 2026).[27]

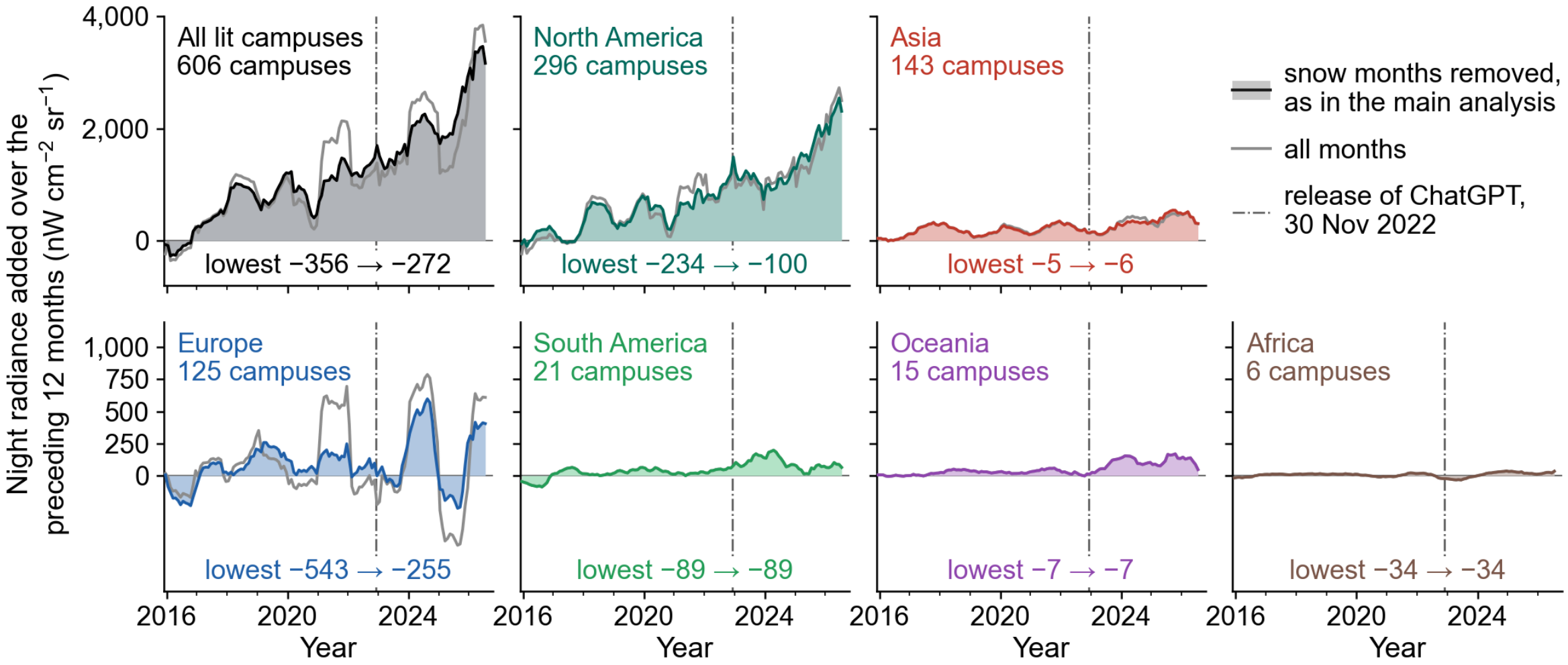

**Figure S5.** Night radiance added over the preceding 12 months within the boundaries of all lit campuses and of the lit campuses of each continent, from 2016 to July 2026, with all months (gray) and with the snow months removed (colored by continent). Each label gives the number of lit campuses and the lowest value before and after the removal.

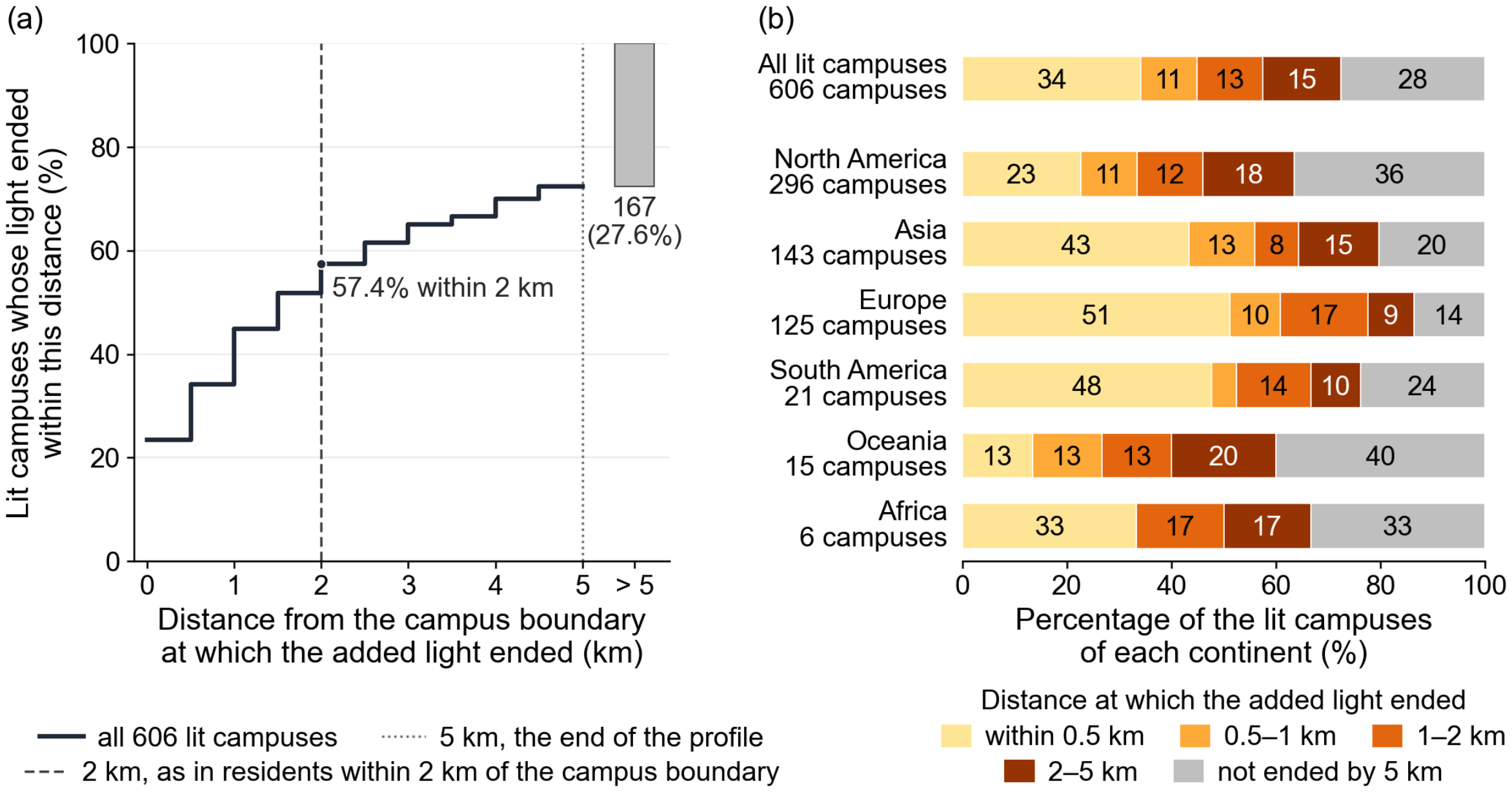

**Figure S6.** (a) Cumulative percentage of the 606 lit campuses by the distance from the campus boundary at which the added light ended. The gray bar marks the 167 lit campuses whose light had not ended by 5 km. (b) Percentage of the lit campuses whose added light ended within 0.5 km, at 0.5–1 km, 1–2 km and 2–5 km from the campus boundary and whose light had not ended by 5 km (gray), for all 606 lit campuses and for each continent. The numbers in the bars are percentages.

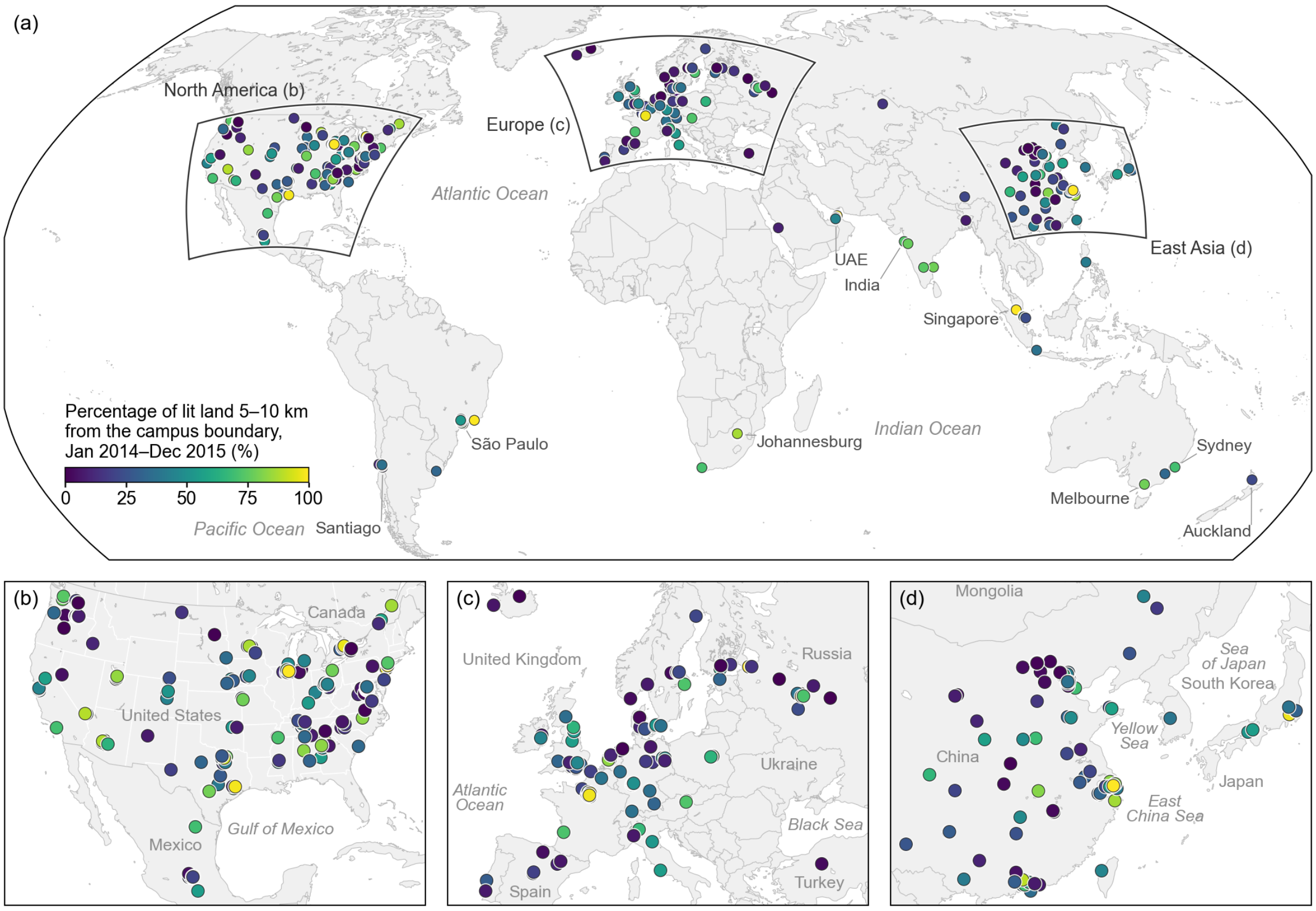

**Figure S7.** (a) Map of the 606 lit campuses by the percentage of lit land 5–10 km from the campus boundary in the baseline, one circle per campus. Outlines in (a) mark the areas enlarged in (b) North America, (c) Europe and (d) East Asia.

**Table S1.** Data center campuses of the inventory by country.

| Country | Campuses | Lit campuses | Median night radiance within the boundaries of the lit campuses ($nW\ cm^{-2}\ sr^{-1}$) | Lit campuses already operating before December 2022 | Lit campuses with an onset after November 2022 | Campuses under construction, planned or announced |
| --- | --- | --- | --- | --- | --- | --- |
| United States | 276 | 275 | 42.8 | 221 | 54 | 185 |
| China | 113 | 105 | 22.6 | 97 | 8 | 66 |
| Germany | 22 | 20 | 27.6 | 19 | 1 | 18 |
| United Kingdom | 18 | 18 | 35.0 | 18 | 0 | 15 |
| France | 14 | 14 | 20.8 | 13 | 1 | 11 |
| Australia | 13 | 13 | 64.7 | 11 | 2 | 21 |
| Mexico | 13 | 13 | 48.3 | 10 | 3 | 3 |
| Brazil | 11 | 11 | 46.4 | 11 | 0 | 12 |
| Netherlands | 11 | 11 | 38.6 | 11 | 0 | 3 |
| Russia | 11 | 11 | 43.1 | 10 | 1 | 3 |
| Malaysia | 10 | 10 | 62.8 | 7 | 3 | 7 |
| Chile | 9 | 9 | 93.5 | 7 | 2 | 6 |
| Canada | 8 | 8 | 65.9 | 7 | 1 | 14 |
| Ireland | 8 | 8 | 52.5 | 8 | 0 | 4 |
| Italy | 9 | 7 | 37.2 | 7 | 0 | 5 |
| Japan | 7 | 7 | 21.6 | 7 | 0 | 17 |
| Sweden | 7 | 7 | 40.9 | 7 | 0 | 5 |
| South Africa | 6 | 6 | 46.1 | 6 | 0 | 0 |
| Spain | 6 | 6 | 35.8 | 5 | 1 | 7 |
| Denmark | 5 | 5 | 32.3 | 5 | 0 | 3 |
| United Arab Emirates | 5 | 5 | 64.7 | 3 | 2 | 3 |
| Other countries | 39 | 37 | 32.1 | 31 | 6 | 112 |
| All | 621 | 606 | 36.0 | 521 | 85 | 520 |

The 21 countries with at least 5 lit campuses are listed, and the other 20 countries are combined. Lit campuses had a mean night radiance of at least 5 $nW\ cm^{-2}\ sr^{-1}$ within the campus boundary in the AI build-out period. The campuses under construction, planned or announced were not operating by 31 July 2026 and are not among the 621 campuses.

**Table S2.** Residents within 2 km of the lit campuses by country.

| Country | Lit campuses | Residents within 2 km | Already lit in the baseline | Unlit in the baseline | Residents with a rise above 5 nW $cm^{-2}$ $sr^{-1}$ | Residents who moved from unlit to lit |
|---|---|---|---|---|---|---|
| United States | 275 | 2,955,171 | 2,884,247 | 70,924 | 868,183 | 31,767 |
| China | 105 | 3,522,043 | 3,078,532 | 443,511 | 2,124,226 | 265,855 |
| Germany | 20 | 981,443 | 939,533 | 41,910 | 156,469 | 14,834 |
| United Kingdom | 18 | 1,081,977 | 1,071,361 | 10,616 | 45,454 | 1,603 |
| France | 14 | 1,000,378 | 996,594 | 3,784 | 89,394 | 180 |
| Australia | 13 | 256,299 | 251,353 | 4,946 | 76,182 | 4,421 |
| Mexico | 13 | 234,322 | 223,429 | 10,893 | 185,849 | 7,769 |
| Brazil | 11 | 791,352 | 790,384 | 968 | 256,035 | 397 |
| Netherlands | 11 | 284,086 | 274,908 | 9,178 | 30,605 | 1,398 |
| Russia | 11 | 877,038 | 859,819 | 17,219 | 725,008 | 8,718 |
| Malaysia | 10 | 399,224 | 390,168 | 9,056 | 325,763 | 4,416 |
| Chile | 9 | 508,433 | 494,803 | 13,630 | 453,101 | 8,450 |
| Canada | 8 | 172,187 | 171,861 | 326 | 49,783 | 289 |
| Ireland | 8 | 355,098 | 354,094 | 1,004 | 23,829 | 381 |
| Italy | 7 | 209,163 | 208,906 | 257 | 36,479 | 15 |
| Japan | 7 | 359,891 | 333,900 | 25,991 | 91,092 | 8,122 |
| Sweden | 7 | 89,803 | 86,570 | 3,233 | 30,771 | 903 |
| South Africa | 6 | 141,830 | 141,821 | 9 | 16,750 | 9 |
| Spain | 6 | 213,857 | 212,384 | 1,473 | 19,295 | 366 |
| Denmark | 5 | 62,248 | 56,962 | 5,286 | 17,752 | 1,507 |
| United Arab Emirates | 5 | 147,697 | 146,263 | 1,434 | 113,234 | 999 |
| Other countries | 37 | 2,858,327 | 2,672,165 | 186,162 | 1,068,405 | 96,973 |
| All | 606 | 17,501,867 | 16,640,057 | 861,810 | 6,803,659 | 459,373 |

**Table S3.** Steps that assembled the campus inventory from the four sources.

| Step | Rule | Kept | Removed |
| --- | --- | --- | --- |
| 1. Sites from four sources | OpenStreetMap objects tagged or named as a data center[21,40]; AI data centers of the Epoch AI register[18]; sites published by 12 hyperscale operators[22] and by other data center operators; sites identified manually on Landsat 8 and Sentinel-2 imagery inside government designated data center clusters[23,24,41] | 6,728 sites: OpenStreetMap 5,437 (4,788 tagged and 649 named), Epoch AI 93, operator sites 1,182 (252 of the 12 hyperscale operators and 930 of other operators), manually identified sites 16 | None |
| 2. Candidate campuses | Sites within 500 m of each other form one candidate campus | 3,286 candidate campuses | None |
| 3. Footprint floor | At least 2 ha of mapped footprint | 829 candidate campuses | 2,457 candidate campuses below 2 ha |
| 4. Operation | An operating data center by 31 July 2026 in at least one source | 686 candidate campuses | 143 candidate campuses: 94 planned or under construction, 24 with no operating building recorded by 31 July 2026, 6 that were not data centers and 19 groups of unbuilt or outlying objects of these candidates |
| 5. Evidence | An operator name, a registry link, power infrastructure within the campus boundary or halls verified on imagery, and no name of a crypto mining operator | 658 candidate campuses | 28 candidate campuses: 21 without such evidence and 7 named after a crypto mining operator |
| 6. Campus boundary | Bounding box of the outlines of each candidate campus padded by 100 m; two boundaries whose overlap covers at least 20% of the smaller boundary are joined into one campus | 621 campuses | 9 candidate campuses merged into an overlapping neighbor and 28 outlying groups of objects joined to their campus |
| 7. Residents | Residents counted within 2 km of the campus boundary and outside it | 621 campuses | None |
| 8. Lit level | Mean radiance within the campus boundary in the AI build-out period of at least 5 $nW\ cm^{-2}\ sr^{-1}$ | 606 lit campuses | 15 unlit campuses |

The 118 candidate campuses not yet operating in step 4 (94 and 24) are among the 520 campuses under construction, planned or announced.

**Table S4.** Cut in the number of residents with a rise above 5 nW $cm^{-2}$ $sr^{-1}$ when the light of each lit campus was moved at least 0.5, 1, 2 and 3 km from populated land.

| Setback from populated land | Lit campuses with a new location | Of these, lit campuses with residents with a rise above 5 nW $cm^{-2}$ $sr^{-1}$ at the actual location | Median cut (25th–75th percentiles) | Lit campuses with a cut of more than half |
| --- | --- | --- | --- | --- |
| 0.5 km | 565 | 543 | 59.6% (12.6–81.6%) | 56.7% |
| 1 km | 503 | 482 | 73.2% (36.7–88.2%) | 68.0% |
| 2 km | 366 | 349 | 86.0% (56.4–96.9%) | 76.5% |
| 3 km | 256 | 243 | 86.5% (51.0–97.1%) | 75.3% |